\documentclass[aps,prb,twocolumn,10pt,superscriptaddress]{revtex4-2}

\usepackage{graphicx}
\usepackage{dcolumn}
\usepackage{bm}
\usepackage{amsmath, amssymb}
\usepackage{tikz}
\usepackage{etoolbox}
\apptocmd{\sloppy}{\hbadness 10000\relax}{}{}
\usepackage[caption=false]{subfig}
\usepackage{stmaryrd}
\usepackage{mathrsfs}

\usepackage{braket}

\newcommand{\abs}[1]{\left\lvert #1\right\rvert}

\begin{document}

\title{Many-body Berry curvatures in Hatsugai-Kohmoto systems}

\author{Thibaut Desort}
\affiliation{
 Laboratoire de Physique des Solides, Universit\'e Paris-Saclay, CNRS UMR 8502, F-91405 Orsay cedex, France
}
\author{Florian Simon}
\affiliation{Technical University of Munich, TUM School of Natural Sciences, Physics Department, 85748 Garching, Germany}
\affiliation{Munich Center for Quantum Science and Technology (MCQST), Schellingstr.~4, 80799 M{\"u}nchen, Germany}
\author{Mark O. Goerbig}
\affiliation{
 Laboratoire de Physique des Solides, Universit\'e Paris-Saclay, CNRS UMR 8502, F-91405 Orsay cedex, France
}
\author{Corentin Morice}
\affiliation{
 Laboratoire de Physique des Solides, Universit\'e Paris-Saclay, CNRS UMR 8502, F-91405 Orsay cedex, France
}

\date{\today}

\begin{abstract}
We investigate possible definitions of the Berry curvature in interacting systems under three requirements: a well-defined non-interacting limit, a connection to the macroscopic Hall conductivity, and direct physical relevance, through the semiclassical description of non-interacting transport. We first derive an expression for the quantum geometric tensor in terms of the Green's function and argue that its naive generalization to interacting systems is insufficient to define a meaningful Berry curvature. We then focus on non-diagonal Hatsugai-Kohmoto models, in which we show that a many-body Berry curvature can be naturally defined. This construction provides a new perspective on the twisted-boundary-condition Berry curvature used by Niu, Thouless and Wu to define the many-body Chern number. Finally, we apply this framework to Haldane models with different interaction structures and obtain their phase diagrams, finding indications that topological phase transitions can be associated not only with closures of the many-body gap but also with crossings of bands of zeros of the Green's function.
\end{abstract}

\maketitle

\section{Introduction}

Topological band theory classifies insulating phases of matter according to their topological invariants, which are related to the presence of protected conducting states at the edge. Calculating the topological invariants of a model is generally performed by integrating its Berry curvature, which characterizes the geometry of its quantum eigenstates. The Berry curvature is however not merely an abstract geometric quantity that serves only to obtain topological invariants or macroscopic observables upon integration \cite{Goldman2024,Yang2025}. Indeed, its $\bm{k}$-space structure was shown to have direct physical significance: it describes the anomalous drift of a single-particle wavepacket, known as the Karplus-Luttinger anomalous velocity, which appears as a first-order correction in the external electric field \cite{Karplus1954}. It was directly measured in a Floquet-engineered optical lattice realizing a topological model \cite{Flaschner2016}. This direct physical interpretation motivates the search for analogous quantities in a wide range of systems.

However, this description breaks down in interacting systems, where Slater determinants are no longer sufficient and the evolution of different one-particle states cannot be described independently. For macroscopic observables such as the Hall conductivity, techniques have nevertheless been developed to relate these observables to intrinsic quantities of the model. Its quantization was established in terms of a many-body Chern number, under the assumptions of a gapped, unique ground state with only local correlations \cite{Niu1985,Avron1985,Yang2019}. This approach still relies on the concept of Berry curvature, but defined over a highly abstract space, namely that of twisted-boundary conditions. As a result, the Berry curvature associated with twisted-boundary conditions carries little physical meaning beyond that already contained in the Hall conductivity itself. This motivates the search for alternative formulations of topological invariants in interacting systems, in particular in terms of quantities such as the single-particle Green's function, which can retain a more direct connection to the microscopic and spectroscopic properties of the system \cite{Ishikawa1986,Volovik2003,Wang2010,Wang2012}. Such a formulation is particularly appealing because it connects many-body topology to experimentally accessible single-particle properties, while also revealing features with no counterpart in non-interacting systems: topological transitions may be driven not only by poles of the Green's function, corresponding to a closing of the single-particle gap, but also by its zeros, which can arise from divergences in the self-energy \cite{Gurarie2011,Fabrizio2022,Blason2023,Setty2024}. Moreover, interactions can give rise to forms of topology that cannot be characterized by single-particle invariants at all. In particular, topologically ordered phases such as fractional quantum Hall states exhibit ground-state degeneracy, fractionalized excitations, and anyonic statistics, with their topological properties instead encoded in quantities such as the structure of the many-body ground-state manifold \cite{Ruegg2012,Rachel2018,Wen2019}. Interactions can also give rise to topological phases already known in the non-interacting framework, as demonstrated by extensions of the Haldane and Kane-Mele models incorporating Hubbard interactions \cite{Rachel2010,Cocks2012,Wu2012,Klein2021}.

In this work, we explore different definitions of Berry curvature in interacting systems and investigate the properties they exhibit. We propose three criteria for an object to qualify as a Berry curvature: (i) it should reproduce the proper non-interacting limit, (ii) the Hall conductivity should be recoverable from it, and (iii) it should admit a semiclassical interpretation, analogous to that of the Karplus-Luttinger anomalous velocity.

Considering the first two requirements, one can turn to topological invariants defined in terms of the Green's function of the system. Indeed, for generic interacting systems, obtaining the eigenstates is generally too difficult, whereas calculating Green's functions has been at the core of numerous numerical approaches for several decades. This led to the definition of the topological invariant $N_3$, which is well-defined when the Green's function has neither poles nor zeros at the chemical potential, as a higher-order winding number of the Green's function \cite{Volovik2003,Ishikawa1986,Ishikawa1987,Gurarie2011}. For non-interacting insulating systems, it coincides with the sum of the Chern numbers of the filled bands. Taking the integrand of this expression as a candidate for a Berry curvature is therefore natural, as it satisfies requirement (i). However, discrepancies between $N_3$ and the Hall conductivity have been reported \cite{He2016,He2016a,Zhao2023}, indicating that such a Berry curvature does not satisfy requirement (ii) regarding this physical observable. These discrepancies are currently the subject of active research, and could provide a diagnostic of exotic phenomena such as fractionalization \cite{PeraltaGavensky2023,Markov2026}, while the question of whether the zeros of the Green's function entering the invariant are physical or merely mathematical remains under debate \cite{Wagner2023,Bollmann2024,Pangburn2026}.

The aim of the present paper is to investigate two approaches to defining a Berry curvature in interacting systems and to assess to what extent these objects retain the desired properties. To this end, we consider the Hatsugai-Kohmoto (HK) model, a specific class of interactions that is diagonal in reciprocal space and has attracted significant attention in recent years, since it provides a natural framework for analytical calculations. The model has also been shown to exhibit several features characteristic of strongly correlated systems, including superconductivity \cite{Phillips2020, Bacsi2025, Corsino2025,Hahn2026}, a Mott insulating phase \cite{Froldi2024,Mai2023}, and non-Fermi-liquid behaviour, as evidenced by the emergence of Fermi arcs \cite{Yang2021,Worm2024}. Its use for the study of correlated topological phases is becoming increasingly widespread \cite{Zhong2022,Jablonowski2023,Wysokinski2023,Desort2025, Flores-Calderon2025}, as recent results suggest that momentum-mixing HK interactions, which we consider in this paper, may provide insights into the Hubbard model \cite{Tenkila2025,Hackner2025,Mai2026,Bai2026,Bai2026a}.

The paper is organized as follows. In Sec.~\ref{sec:qgt}, we introduce a non-interacting approach showing that the Berry curvature can be obtained from the Green's function via the quantum geometric tensor. We then propose a natural generalization of this formula to interacting systems, test it in simple cases and conclude that it cannot provide a general definition of a Berry curvature in interacting systems. We next investigate another approach based on models that dimerize, considering first orbital HK interactions and then momentum-mixing HK interactions, which we define in Sec.~\ref{sec:non_diag_hk}. In Sec.~\ref{sec:two_berry}, we study these systems at half-filling, show that, under certain assumptions, they can be effectively described in terms of two-particle states, and finally introduce a two-particle Berry curvature. We also provide examples of this new object in Sec.~\ref{sec:examples}.
Finally, we discuss the definition of the two-particle Berry curvature, showing that it may be specific to systems that effectively reduce to smaller Hubbard clusters, and we examine its relationship with the twisted-boundary-condition Berry curvature in Sec.~\ref{sec:discussion}.

\section{Quantum geometric tensor expressed from Green's functions}\label{sec:qgt}
In this section, we explore a first possible definition of the Berry curvature in interacting systems. We start by observing that the quantum geometric tensor (QGT), whose imaginary part corresponds to the Berry curvature, can be expressed in terms of the non-interacting Green's function. Green's functions are a natural framework for describing interacting systems, in particular accounting for the frequency dependence of the excitation spectrum, while still retaining a single-particle meaning. We then propose a generalization of this formulation to the interacting case, and discuss why we finally discard this approach.

\subsection{Non-interacting case}

\subsubsection{Definitions}

In this paragraph, we define the non-interacting quantities that will be used throughout the following.
Let us consider generic two-dimensional non-interacting systems described by the Hamiltonian
\begin{equation}\label{eq:ni_h}
	H_0 = \sum_{\bm{k}\lambda} \epsilon_{\bm{k}\lambda} n_{\bm{k}\lambda},
\end{equation}
where $\bm{k}=(k_x,k_y)$ denotes the quasimomentum, $\lambda$ is a band index, and $\epsilon_{\bm{k}\lambda}$ is the eigenenergy associated with the quantum numbers $\bm{k},\lambda$. The eigenstates of this Hamiltonian are given by Bloch's theorem, and we denote by $\ket{u_{\bm{k}\lambda}}$ their periodic part, which are eigenstates of the Bloch Hamiltonian $H_0(\bm{k})$.

The QGT at a given $\bm{k}$ for band $\lambda$ is defined as
\begin{equation}\label{eq:qgt}
	Q_{xy}^\lambda(\bm{k}) = \bra{\partial_{k_x} u_{\bm{k}\lambda}} (1-\ket{u_{\bm{k}\lambda}}\bra{u_{\bm{k}\lambda}})\ket{\partial_{k_y} u_{\bm{k}\lambda}}.
\end{equation}
Its real part yields the infinitesimal distance between two infinitesimally close states \cite{Provost1980}
\begin{equation}\label{eq:distance_qgt}
	d(\ket{u_{\bm{k}\lambda}},\ket{u_{\bm{k}+\bm{\delta k}\lambda}}) = \mathfrak{Re}\left( Q_{\mu\nu}^{\lambda}\right) \text{d}k_x \text{d}k_y,
\end{equation}
while its imaginary part contains information about the path $\bm{\delta k}$ connecting the two states. It is related to the Berry curvature through
\begin{equation}
	\mathfrak{Im}\left[ Q_{xy}^{\lambda}(\bm{k})\right] = -\frac{\mathcal{B}_\lambda(\bm{k})}2.
\end{equation}
An expression for the QGT in interacting systems would therefore naturally provide an expression for the Berry curvature.

We recall that the retarded Green's function for a non-interacting system is defined as
\begin{equation}
	\bm{G}_0^R(\omega) = \left[(\omega+i0^+)\mathbf{1}-H_0\right]^{-1}.
\end{equation}
$H_0$, and consequently $\bm{G}_0^R$, are diagonal in $\bm{k}$, so that
\begin{align}
	\bm{G}_0^R(\omega) &= \text{diag}\left[\bm{G}_0^R(\bm{k};\omega)\right]
\end{align}
with
\begin{align}
\bm{G}_0^R(\bm{k};\omega) &= \sum_\lambda \frac1{\omega+i0^+-\epsilon_{\bm{k}\lambda}} \ket{u_{\bm{k}\lambda}}\bra{u_{\bm{k}\lambda}}. \label{eq:def_green_ni}
\end{align}

\subsubsection{Expression of the QGT}

Starting from the two definitions given in the previous paragraph, we show in App.~\ref{app:qgt_green} that, for non-interacting systems, the QGT can be written as
\begin{equation}\label{eq:formule_mark}
	Q_{xy}^\lambda(\bm{k}) = \lim_{\omega\to\epsilon_{\bm{k}\lambda}} \mathcal{Q}_{xy}^\lambda(\bm{k};\omega),
\end{equation}
where we have defined the frequency-dependent generalisation of the QGT by
\begin{multline}\label{eq:dynamical_qgt}
	\mathcal{Q}_{xy}^\lambda(\bm{k};\omega) = \bra{u_{\bm{k}\lambda}}\left[\partial_{k_x} \bm{G}_0^R(\bm{k};\omega)^{-1}\right]^\dagger \bm{G}_0^R(\bm{k};\omega)^\dagger  \\
	\times P^\lambda_\perp(\bm{k}) \bm{G}_0^R(\bm{k};\omega) \left[\partial_{k_y} \bm{G}_0^R(\bm{k};\omega)^{-1}\right]\ket{u_{\bm{k}\lambda}},
\end{multline}
where $P^\lambda_\perp =\mathbf{1}-\ket{u_{\bm{k}\lambda}}\bra{u_{\bm{k}\lambda}}$ is the projector onto the subspace orthogonal to $\ket{u_{\bm{k}\lambda}}$.

This formula reproduces the correct non-interacting Berry curvature while avoiding a formulation based on derivatives of the Hamiltonian eigenstates. However, it still involves a product of four Green's functions, making it numerically demanding. This is also the case for the computation of the topological invariant $N_3$, which requires evaluating the trace of a product of four Green's functions and their derivatives.

\subsection{Generalization for interacting systems}

A natural generalization of Eq.~(\ref{eq:formule_mark}) to interacting systems would be to replace the non-interacting Green's function by its interacting counterpart. One must then determine how the eigenstates and eigenenergies should be generalized in order to obtain a meaningful expression in the interacting framework.

\subsubsection{Proposal}

We first need to provide a general formulation of the frequency-dependent quantity $\mathcal{Q}_{xy}^\lambda$ in Eq.~(\ref{eq:dynamical_qgt}):
\begin{itemize}
	\item $\bm{G}_0$ is replaced by its interacting counterpart $\bm{G}=\left[\omega\mathbf{1}-H_0-\bm{\Sigma}\right]^{-1}$, where $\bm{\Sigma}$ is the self-energy.
	\item The eigenstates may, a priori, depend on frequency, $\ket{u^\text{int}_{\bm{k}\lambda}(\omega)}$. However, the Green's function is not a Hermitian operator. We therefore propose to use the eigenstates of the Hermitian part of $H_0+\bm{\Sigma}$. This choice is not justified at this stage and we explain in the next paragraph why it is nevertheless natural, in particular for mean-field models.
\end{itemize}

Finally, in Eq.~(\ref{eq:formule_mark}), one evaluates the frequency-dependent QGT at a given eigenenergy. In other words, for a non-interacting system, the frequency-dependent QGT is evaluated precisely at an excitation energy, where a particle excitation exists. In interacting systems, however, an energy band may be split or broadened by interactions, causing the quasiparticle weight to be distributed over a range of frequencies. These effects are directly encoded in the spectral function $A(\bm{k};\omega)$, which is not band-resolved in the interacting case. We therefore define the eigenstate-resolved quantity
\begin{equation}
	A(\bm{k}\lambda;\omega) = -\frac1\pi \mathfrak{Im}\left[\bra{u^\text{int}_{\bm{k}\lambda}(\omega)}\bm{G}(\omega)\ket{u^\text{int}_{\bm{k}\lambda}(\omega)}\right].
\end{equation}
By trace invariance, we directly recover
\begin{equation}
	\sum_\lambda A(\bm{k}\lambda;\omega) = A(\bm{k};\omega).
\end{equation}
We then propose the following definition of the QGT in interacting systems, which incorporates the dynamical information contained in $\mathcal{Q}$ at any frequency where a one-particle excitation can occur, weighted by its spectral weight,
\begin{equation}\label{eq:generalization_qgt}
	Q_{xy}^\lambda(\bm{k};\omega) = \int_{-\infty}^\mu \mathcal{Q}_{xy}^\lambda(\bm{k};\omega) A(\bm{k}\lambda;\omega)\text{d}\omega.
\end{equation}
For a given interacting model, this quantity is no longer a fundamental characteristic of a band, as it was in the non-interacting case. Indeed, the spectrum of an interacting system generally depends strongly on the filling, while the index $\lambda$ is arbitrary, as it only labels the eigenstates of the Hermitian part of the Green's function. A more meaningful quantity would therefore be
\begin{equation}
	Q_{xy} = \sum_{\text{filled }\lambda} Q_{xy}^\lambda,
\end{equation}
which simultaneously accounts for the geometric information associated with all one-particle excitations below the Fermi level.

\subsubsection{Benchmark on simple models}

We now investigate the behavior of the proposed generalization in two different settings: mean-field models and band-diagonal Hatsugai-Kohmoto models. We start from the non-interacting Hamiltonian $H_0$ introduced in Eq.~(\ref{eq:ni_h}).

\paragraph{Mean-field models.}
Let us consider the antiferromagnetic mean-field treatment of the Hubbard interaction on a bipartite lattice, with sublattice indices $\alpha\in\lbrace A,B\rbrace$ and Bravais positions $i$
\begin{equation}
	U\sum_{i\alpha} n_{i\alpha\uparrow} n_{i\alpha\downarrow} \approx U \sum_{i\alpha\sigma} n_{i\alpha\sigma} \langle n_{\alpha\bar\sigma}\rangle \, + \, \text{constant term},
\end{equation}
where $\langle n_{\alpha\bar\sigma}\rangle$ are the mean-field parameters. The mean-field Hamiltonian $H_\text{MF}$ can then be written for spin $\sigma$ as
\begin{multline}
	H_\text{MF}^\sigma(\bm{k}) = H_0^\sigma(\bm{k}) + U\frac{\langle n_{A\bar\sigma}\rangle+\langle n_{B\bar\sigma}\rangle}2\mathbf{1} \\ + U\frac{\langle n_{A\bar\sigma}\rangle-\langle n_{B\bar\sigma}\rangle}2\sigma_z,
\end{multline}
where $\sigma_z$ is the diagonal Pauli matrix. From this effective Hamiltonian $H_\text{MF}$, one can obtain the eigenenergies, eigenstates, and mean-field Green's function $\bm{G}_\text{MF}$, and hence the quantum geometric tensor at the quadratic mean-field level using Eq.~(\ref{eq:formule_mark}). We now compare this result with first-order perturbation theory.

At first order in $U$, with $\bm{\Sigma}^{(1)}$ denoting the self-energy of the model at this order, we have the identity
\begin{equation}
	H_0(\bm{k}) + \bm{\Sigma}^{(1)}(\bm{k};\omega) = H_\text{MF}(\bm{k}).
\end{equation}
Following the prescriptions of the previous paragraph, we have $\bm{G}^{(1)} = \bm{G}_\text{MF}$ and $\ket{u^\text{int}_{\bm{k}\lambda}(\omega)} = \ket{u^\text{MF}_{\bm{k}\lambda}}$. The proposed approach is therefore trivially satisfied. This justifies our choice of eigenstates: part of the interaction effects is encoded in the Hermitian part of the Hamiltonian and, at least at the mean-field level, once the correct order parameter around which to expand is known, the correct topology is recovered. Moreover, the resulting mean-field Berry curvature reproduces the semiclassical transport equations at the mean-field level, as it coincides with the Berry curvature obtained from first-order perturbation theory through our formula.

\begin{figure*}[!ht]
    \centering
    \subfloat[]{%
        \includegraphics[width=0.33\textwidth]{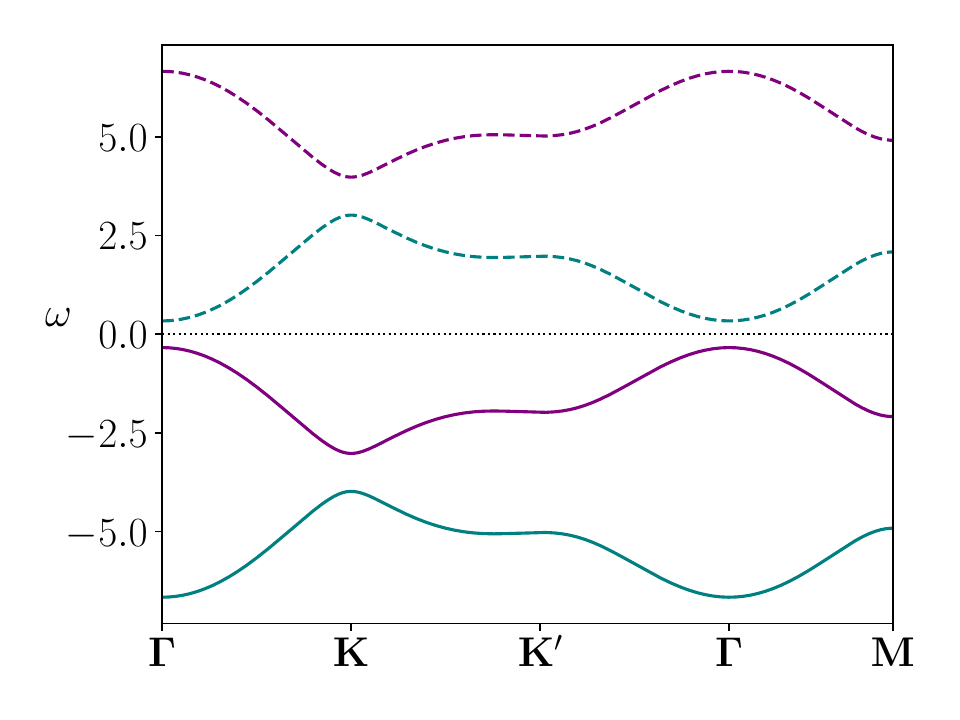}%
        \label{fig:bandHK_half}%
    }
    \hfill
    \subfloat[]{%
        \includegraphics[width=0.33\textwidth]{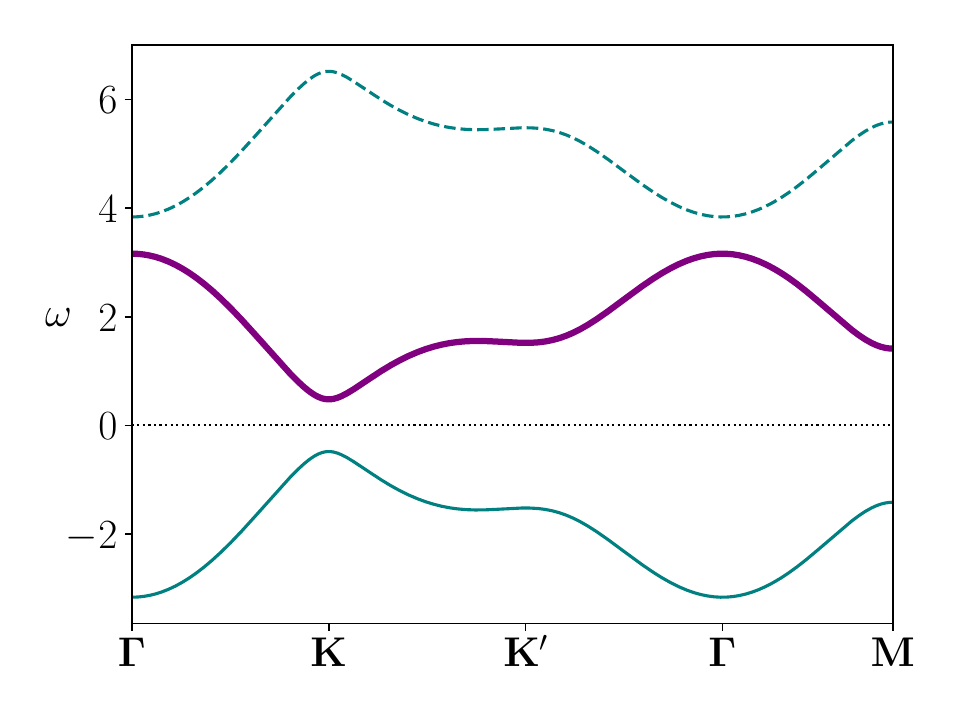}%
        \label{fig:bandHK_quarter}%
    }
    \hfill
    \subfloat[]{%
        \includegraphics[width=0.33\textwidth]{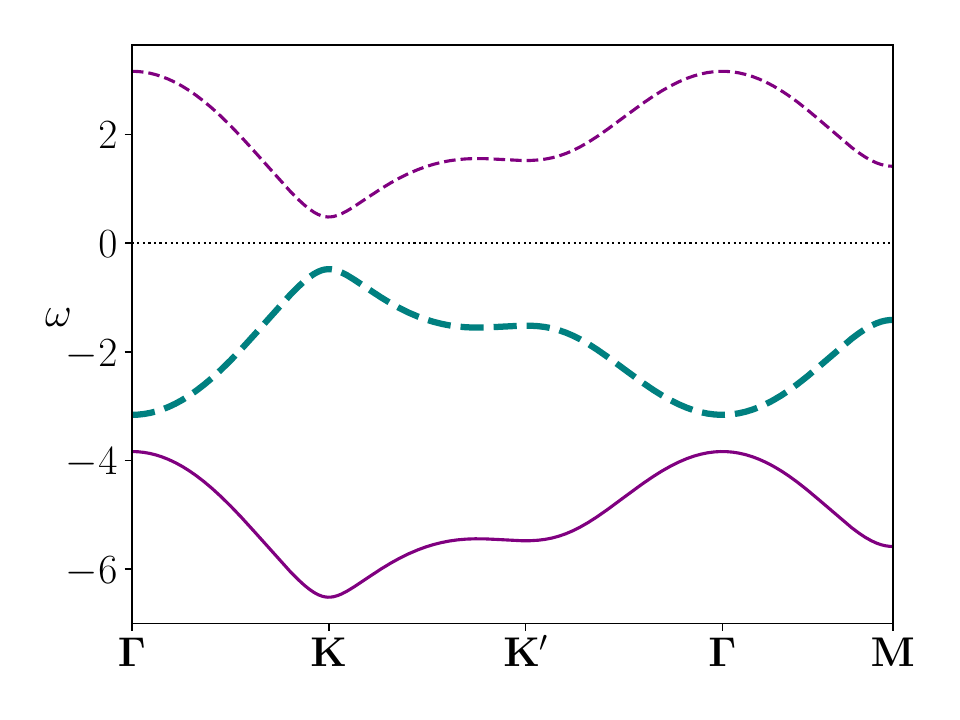}%
        \label{fig:bandHK_threequarter}%
    }

    \caption{Poles of the Green's function for a band-diagonal Hatsugai-Kohmoto model where the non-interacting model is a Haldane model over a path in the reciprocal space of the honeycomb lattice. Colours indicate the original non-interacting band: teal for band minus, purple for band plus. Dashed lines indicate the poles corresponding to an excitation leading to a doubly-occupied state. The width of the line indicates the residue of the pole. The chemical potential is indicated with a dotted line. (a) half-filling (b) quarter-filling (c) three-quarter filling. At half-filling, the four excitation bands are visible while for the two other cases, one of the excitation bands disappears.}
    \label{fig:bandHK}
\end{figure*}

\paragraph{Band-diagonal Hatsugai-Kohmoto models.} We consider a Hatsugai-Kohmoto model \cite{Hatsugai1992} written in the diagonal basis of $H_0$
\begin{equation}
	H^\text{band}_\text{HK} = U\sum_{\bm{k}\lambda} n_{\bm{k}\lambda\uparrow} n_{\bm{k}\lambda\downarrow}.
\end{equation}
This introduce an additional ingredient with respect to mean-field: this interaction can affect the filling and generate doubly occupied states. We assume that the non-interacting model $H_0$ is spin-degenerate, $\epsilon_{\bm{k}\lambda\sigma}=\epsilon_{\bm{k}\lambda}$.
The Green's function of the full model is diagonal in the band basis and is given by
\begin{equation}
	G(\bm{k}\lambda\sigma;\omega) = \frac{1-\langle n_{\bm{k}\lambda\bar\sigma}\rangle}{\omega-(\epsilon_{\bm{k}\lambda}-\mu)} + \frac{\langle n_{\bm{k}\lambda\bar\sigma}\rangle}{\omega-(\epsilon_{\bm{k}\lambda}+U-\mu)},
\end{equation}
where the expectation values $\langle n_{\bm{k}\lambda\sigma}\rangle$ remain to be determined. The corresponding self-energy, obtained from the Dyson equation, is
\begin{equation}
	\Sigma(\bm{k}\lambda\sigma;\omega) = \frac{U\langle n_{\bm{k}\lambda\bar\sigma}\rangle}{1-U(1-\langle n_{\bm{k}\lambda\bar\sigma}\rangle) G_0(\bm{k}\lambda\sigma;\omega)}.
\end{equation}
We now consider a two-band model at three insulating fillings: half-filling, quarter-filling, and three-quarter filling. The quarter-filled and three-quarter-filled regimes are insulating provided that the interaction strength $U$ is sufficiently large compared with the original non-interacting bandwidth. In these cases, the expectation values $\langle n_{\bm{k}\lambda\sigma}\rangle$ are given in Tab.~\ref{tab:population_bandHK}. The corresponding poles of the Green's functions are shown in Fig.~\ref{fig:bandHK}. The poles below the chemical potential contribute to the spectral function. Since the Green's function is diagonal in both $\bm{k}$ and $\lambda$ (and so is the self-energy), the eigenstates $\ket{u^\text{int}_{\bm{k}\lambda}(\omega)}$ are independent of $\omega$ and once again coincide with the eigenstates of the non-interacting model.

\begin{table}
	\begin{tabular}{c|c|c}
    \textbf{Filling}
    & $\langle n_{\bm{k}+\sigma}\rangle$
    & $\langle n_{\bm{k}-\sigma}\rangle$ \\[2pt] \hline \noalign{\vskip 2pt}
    Half-filled
    & $\frac{1}{2}$
    & $\frac{1}{2}$ \\[2pt]
    Quarter-filled    & $0$
    & $\frac{1}{2}$ \\[2pt]
    Three-quarter-filled    & $\frac{1}{2}$
    & $1$
\end{tabular}
	\caption{Expectation values for the population of the one-particle states for different insulating fillings.}
	\label{tab:population_bandHK}
\end{table}

For the quarter-filled and half-filled cases, the spectral function only contains poles corresponding to the original non-interacting bands: at half-filling, both bands are present, while at quarter-filling, only band minus is present. Consequently, in Eq.~(\ref{eq:generalization_qgt}), we only need to evaluate the Green's function around $\omega\approx \epsilon_{\bm{k}\lambda}-\mu$, where it takes the form
\begin{equation}
	G(\bm{k}\lambda\sigma;\omega) \approx (1-\langle n_{\bm{k}\lambda\bar\sigma}\rangle) G_0(\bm{k}\lambda\sigma;\omega).
\end{equation}
Since the expectation values are $\bm{k}$-independent, as shown in Tab.~\ref{tab:population_bandHK}, they cancel in Eq.~(\ref{eq:dynamical_qgt}), yielding the non-interacting QGT.

For the three-quarter-filled case, the same argument applies to band plus. For band minus, however, the spectral function now contains the second excitation band. Around this excitation band, $\omega\approx \epsilon_{\bm{k}-}-\mu+U$, the Green's function is
\begin{equation}
	G(\bm{k}-\sigma;\omega)\approx \frac1{\omega-(\epsilon_{\bm{k}-}-\mu+U)}.
\end{equation}
Repeating the derivation of Eq.~(\ref{eq:formule_mark}) in App.~\ref{app:qgt_green} for a Green's function of this form leads to the same conclusion: the band-resolved QGT remains unchanged when interactions are included.

\subsubsection{Limitations}

The generalization of the non-interacting formula appears to be meaningful, at least for systems that remain close to a single-particle description, such as mean-field approximations and band-diagonal Hatsugai-Kohmoto systems.

However, the effects of the non-Hermitian part of the self-energy are, a priori, not captured by this method. In Ref.~\cite{Wang2013}, the introduction of the concept of the topological Hamiltonian for computing the invariant $N_3$ showed that a quasiparticle-like approach can fail to capture the topology of the system. The authors compared the result obtained from the topological Hamiltonian with that obtained from the direct Berry curvature of the eigenstates of $H_0+\bm{\Sigma}$. Although our approach is not exactly equivalent, the underlying idea is similar, and comparable limitations are therefore expected.

Finally, this approach is only relevant when there exists a basis in which the Green's function is diagonal, allowing us to continue working with Hermitian operators. Moreover, in the construction of the dynamical QGT, there is no guarantee that the resulting Berry curvature integrates to the Hall conductivity. For instance, in the next section, we study systems that can be described by a Berry curvature satisfying the requirements stated in the introduction, but which does not fit the formulation presented in this section. This shows that Eq.~(\ref{eq:formule_mark}) cannot provide a general definition of Berry curvature for interacting systems.

\section{Non-diagonal Hatsugai-Kohmoto models}\label{sec:non_diag_hk}
In the previous section, we considered an approach in which the interactions ultimately do not significantly mix the non-interacting degrees of freedom. We now address this limitation by considering analytically solvable models in which the interaction term couples different non-interacting quantum numbers. These models will then be used in the next section to exemplify our definition of the many-body Berry curvature.

Starting from the Hubbard interaction and Fourier transforming it, we obtain, with $\alpha$ denoting a sublattice index,
\begin{equation}
	H_\text{Hubbard} = \frac{U}{N} \sum_{{\bm{k}},{\bm{k'}},{\bm{q}}} c_{{\bm{k}}+{\bm{q}}\alpha\uparrow}^\dagger c_{{\bm{k}}\alpha\uparrow} c_{{\bm{k'}}-{\bm{q}}\alpha\downarrow}^\dagger c_{{\bm{k'}}\alpha\downarrow}.
\end{equation}
In this section, we focus on the terms with $\bm{q}=\mathbf{0}$. When $\bm{k'}=\bm{k}$, the interaction is diagonal in reciprocal space and only couples the non-interacting bands. When $\bm{k'}\neq\bm{k}$, the interaction couples two different $\bm{k}$-sectors. To study these two cases separately, we introduce two types of Hatsugai-Kohmoto interactions that will be used in the next section. The first couples the non-interacting bands, while the second couples different momenta \cite{Worm2024}.

\subsection{Orbital models}

On the honeycomb lattice, with $\alpha\in\lbrace A,B\rbrace$ denoting a sublattice index, we consider the following class of models, which can be written as a sum of independent ${\bm{k}}$-sector Hamiltonians
\begin{equation}\label{eq:orbital_hk}
	H = \sum_{\bm{k}} H({\bm{k}}) = \sum_{\bm{k}} \left[ H_0({\bm{k}}) + H_\text{HK}^\text{orbital}({\bm{k}})\right],
\end{equation}
where the orbital Hatsugai-Kohmoto interaction is
\begin{equation}
	H_\text{HK}^\text{orbital}({\bm{k}}) = U\sum_{\alpha} n_{{\bm{k}}\alpha\uparrow}n_{{\bm{k}}\alpha\downarrow},
\end{equation}
and the non-interacting Bloch Hamiltonian is
\begin{multline}\label{eq:def_h0}
	 H_0({\bm{k}}) = \sum_{\sigma}\left(t\gamma_{\bm{k}} c_{{\bm{k}}B\sigma}^\dagger c_{{\bm{k}}A\sigma} + \text{h.c.}\right) \\+ \sum_{\alpha\sigma} \big[h_0({\bm{k}})-\mu+(-1)^\alpha  h_z^\sigma({\bm{k}})\big]n_{{\bm{k}}\alpha\sigma},
\end{multline}
where $\gamma_{\bm{k}}$ is the usual nearest-neighbour coupling structure factor of the honeycomb lattice, while $h_0$ and $h_z$ depend on the model under consideration. This non-interacting model has two bands, which we label $-$ for the lower band and $+$ for the upper band.

In the following, we focus on a model with a non-interacting topological structure: the spinful Haldane model. The Haldane model \cite{Haldane1988} was originally defined for a single spin species. Here, we consider its spin-degenerate version
\begin{equation}
	H_0 = H_\text{Haldane}^\uparrow + H_\text{Haldane}^\downarrow.
\end{equation}
This model is obtained by starting from gapped graphene with a Semenoff mass $\Delta$ and adding a complex second-neighbour hopping in real space, with modulus $t'$ and phase $\varphi$. For simplicity, we set $\varphi=\pi/2$.

Using Eq.~(\ref{eq:def_h0}), this corresponds to choosing
\begin{equation}
	h_0(\bm{k})=0 \text{ and } h_z^\sigma(\bm{k}) = \Delta -2t'\sum_{i=1}^3 \sin(\bm{k}\cdot\mathbf{b}_i),
\end{equation}
where $\mathbf{b}_i$ are the three next-nearest-neighbour vectors on the honeycomb lattice.

\subsection{Momentum-mixing models}

The first type of Hatsugai-Kohmoto interaction considered above mixes orbital degrees of freedom. We now consider the mixing of different $\bm{k}$-sectors. Such an interaction is a momentum-mixing Hatsugai-Kohmoto interaction with momentum $\bm{Q}$ \cite{Worm2024},
\begin{equation}
	H_\text{HK+Q}(\mathbf{Q}) \propto \sum_{\bm{k}} n_{{\bm{k}}\alpha\uparrow}n_{{\bm{k}}+\mathbf{Q}\alpha\downarrow}.
\end{equation}
To retain a reasonably tractable model, the interaction term should preserve the possibility of reducing the problem to small effective Hilbert spaces. Indeed, without any constraint on $\mathbf{Q}$, the interaction couples all one-particle states. To simplify the problem, we adopt the strategy of Ref.~\cite{Worm2024} and restrict $\mathbf{Q}$ to be commensurate with the lattice under consideration. This means that there exists an integer $n$ such that $\bm{k}$ and $\bm{k}+n\mathbf{Q}$ are equivalent. The dimension of the effective Hilbert spaces is then reduced to $2^{2n \times M}$, where $M$ is the number of orbitals in one unit cell. The case $n=1$ corresponds to the orbital Hatsugai-Kohmoto interaction considered in the previous subsection.

However, even for $n=2$, the Hilbert-space dimension remains large when spin and sublattice degrees of freedom are included. To further simplify the problem, we remove the spin degree of freedom and couple states through the sublattice index $\alpha$. We consider a non-interacting model $H_0=\sum_{\bm{k}} H_0(\bm{k})$ on a bipartite lattice with $\alpha\in\lbrace A,B\rbrace$, to which we add the interaction
\begin{equation}
	H_\text{HK+Q} = U\sum_{\bm{k}\alpha} n_{\bm{k}\alpha} n_{\bm{k}+\mathbf{Q}\alpha},
\end{equation}
where $\mathbf{Q}$ is a vector such that $2\mathbf{Q}$ is a Bravais lattice vector, and where the sum over $\bm{k}$ runs over half of the first Brillouin zone, denoted $\mathcal{BZ}/2$, to avoid double counting.
The total Hamiltonian can then be written as
\begin{multline}
	H = \sum_{\bm{k}\in\mathcal{BZ}/2} H_\mathbf{Q}(\bm{k}),
	\text{ with } H_\mathbf{Q}(\bm{k}) = H_0(\bm{k})+H_0(\bm{k}+\mathbf{Q}) \\+ U\left(n_{\bm{k}A}n_{\bm{k}+\mathbf{Q}A} + n_{\bm{k}B} n_{\bm{k}+\mathbf{Q}B}\right).
\end{multline}
In the following, we illustrate some theoretical results for the Haldane model introduced in the previous subsection.

\subsection{Obtaining the ground state}

Both these Hamiltonians reduce to a sum of independent Hubbard dimers. Any eigenstate of the system can therefore be written as 
\begin{equation}\label{eq:eigenstate_product}
	\ket{e} \equiv \bigotimes_{{\bm{k}}} \ket{e_{\bm{k}}},
\end{equation}
where $\ket{e_{\bm{k}}}$ is an eigenstate of the Hubbard dimer described by $H(\bm{k})$ for the orbital model and by $H_{\mathbf{Q}}(\bm{k})$ for the momentum-mixing model. The product runs over the full Brillouin zone in the first case and over half of the Brillouin zone in the second.
However, because the eigenenergies may depend on $\bm{k}$, minimizing the total energy subject to a fixed number of particles is a non-trivial problem.
The ground state of the full system described by $H$ can be written as
\begin{equation}
	\ket{0} \equiv \bigotimes_{{\bm{k}}} \ket{f_{\bm{k}}}.
\end{equation}
The corresponding total energy is, since the dimers are independent,
\begin{equation}
	E_0 = \sum_{\bm{k}} E\left[\ket{f_{\bm{k}}}\right],
\end{equation}
with $E\left[\ket{f_{\bm{k}}}\right] = \bra{f_{\bm{k}}} H({\bm{k}})\ket{f_{\bm{k}}}$ denoting the energy of the state $\ket{f_{\bm{k}}}$.
For $\ket{0}$ to be the true ground state, the total energy $E_0$ must be minimized under the constraint of a fixed total particle number. Since $H(\bm{k})$ commutes with the particle number $n_{\bm{k}}$, each $\ket{f_{\bm{k}}}$ must be chosen as the ground state of $H({\bm{k}})\vert_{j_{\bm{k}} \text{ part}}$, restricted to the sector with $j_{\bm{k}}\in\llbracket 0,4\rrbracket$ particles. If the filling condition requires $M$ electrons in the system, this leads, a priori, to the constrained optimization problem
\begin{equation}
	E_0 = \min_{\substack{\lbrace j_{\bm{k}}\rbrace \\ \sum_{\bm{k}} j_{\bm{k}} = M}} \sum_{\bm{k}} E^{j_{\bm{k}}}_\text{min}.
\end{equation}
This is a non-trivial optimization problem.
To avoid addressing this problem, we assume in the following that the system is at half-filling and that the filling is distributed equally among all Hubbard dimers, so that $j_{\bm{k}}=2$ for every $\bm{k}$. We also assume that the corresponding many-body ground state is unique and gapped. For the orbital models, for instance, we can then write
\begin{align}
	\ket{0} &\equiv \bigotimes_{\bm{k}} \ket{0_{\bm{k}}} \\
	&= \left[\prod_{{\bm{k}}} \left(\sum_{\substack{\alpha_1\sigma_1 \\ \alpha_2\sigma_2}} u_{{\bm{k}} \alpha_1\sigma_1\alpha_2\sigma_2}^n c_{{\bm{k}}\alpha_1\sigma_1}^\dagger c_{{\bm{k}}\alpha_2\sigma_2}^\dagger \right)\right] \ket\varnothing,\label{eq:ground_orbitalHK}
\end{align}
where the ground state clearly contains two particles in each $\bm{k}$-sector, and where $u_{{\bm{k}} \alpha_1\sigma_1\alpha_2\sigma_2}^n$ are complex coefficients obtained by diagonalizing the Hubbard dimers. We use the notation $\ket{f_{\bm{k}}}=\ket{0_{\bm{k}}}$ for the ground state in the two-particle sector of $H(\bm{k})$ or $H_\mathbf{Q}(\bm{k})$.

App.~\ref{app:spinful_haldane} demonstrates analytically that, for the orbital HK spinful Haldane model, the ground state is indeed unique and gapped and lies in the two-particle sector whenever the interaction strength is smaller than the critical value
\begin{equation}\label{eq:critical_u}
	U_c = 2\min_\pm \left\vert \Delta\mp 3\sqrt3 t'\right\vert.
\end{equation}
For the momentum-mixing HK Haldane model, no such bound exists, and we have verified numerically that this assumption holds over the range of parameters tested.

\section{Two-particle Berry curvatures}\label{sec:two_berry}

We now seek to construct a Berry-curvature-like object for non-diagonal Hatsugai-Kohmoto systems. In Sec.~\ref{sec:qgt}, we started from non-interacting formulae and attempted to generalize them, following requirements (i) and (ii) introduced above. However, one key aspect distinguishing the Berry curvature from topological invariants is its ability to capture semiclassical dynamics. In order to obtain an object that provides information beyond the topological classification of a given phase, we therefore turn to requirement (iii) and derive an expression for the dynamics of wavepackets. Given our assumption about the ground state, the natural elementary wavefunction in this setting is a two-particle state. We consequently study its evolution in the presence of a weak electric field.

\subsection{Evolution of a two-particle state}

Under an electric field $\bm{E}$, the quasimomentum satisfies the relation
\begin{equation}
	\dot{\bm{k}} = -\frac{e}\hbar \bm{E} \Rightarrow \bm{k}(t) = \bm{k}_0 - \frac{e}\hbar \bm{E}t,
\end{equation}
where $e$ is the electronic charge. We assume that, at time $t=0$, a pair of electrons is prepared in the ground state of a Hubbard dimer at a given $\bm{k}$. We denote this ground state by $\ket{0_{\bm{k}}}$ and show in App.~\ref{app:time_evolution} that its time evolution is given by
\begin{equation}\label{eq:kp_two}
	\bra{0_{\bm{k}}(t)} {\bm{v}} \ket{0_{\bm{k}}(t)} = \frac{\bm{\nabla}_{\bm{k}} E_0({\bm{k}}(t))}{\hbar} + \frac{e \bm{E}}{\hbar} \times \left[\mathcal{B}_0({\bm{k}}(t))\mathbf{e}_z\right],
\end{equation}
where $E_0(\bm{k}(t))$ is the ground-state energy of the Hubbard dimer at $\bm{k}=\bm{k}(t)$ and $\mathcal{B}_0({\bm{k}})$ is defined from the ground state, with two particles at each ${\bm{k}}$, as \begin{equation}\label{eq:two_berry}
	\mathcal{B}_0({\bm{k}})=i\left(\bra{\partial_{k_x} 0_{\bm{k}} } \partial_{k_y} 0_{\bm{k}} \rangle - \bra{\partial_{k_y} 0_{\bm{k}} } \partial_{k_x} 0_{\bm{k}} \rangle\right).
\end{equation}
We refer to this object as the \emph{two-particle Berry curvature}.
When considering the lowest two-particle band of the Hubbard dimer, the two-particle Berry curvature is simply the corresponding geometric Berry curvature: it describes Berry-phase effects within this particular subspace.

This equation is reminiscent of the Karplus-Luttinger anomalous velocity for one-particle states. Here, it describes the dynamics of a pair of electrons initially prepared at the same quasimomentum in the ground state of the system. It therefore provides an equation of motion for the center of mass of the two particles.

In the next paragraph, we examine whether this two-particle Berry curvature also satisfies the two other requirements introduced above: possessing a meaningful non-interacting limit and yielding the Hall conductivity.

\subsection{Other requirements}

\subsubsection{Non-interacting limit}

In the non-interacting limit, the half-filled ground state $\ket{0_{\bm{k}}}$ can be written as the Slater determinant formed by the states of the lower band
\begin{multline}
	\ket{0_{\bm{k}}} = c_i^\dagger c_j^\dagger \ket\varnothing
	\text{ with } \\
	(i,j)=\begin{cases}(\bm{k}-\uparrow,\bm{k}-\downarrow) \text{ for orbital HK,}\\
	(\bm{k}-,\bm{k}+\mathbf{Q}-) \text{ for momentum-mixing HK}.
	\end{cases}
\end{multline}
The two-particle Berry curvature can then be expressed, by differentiating the Slater determinant, as
\begin{multline}
	\mathcal{B}_0({\bm{k}}) = i\left(\bra{\partial_{k_x} u_{i}}\otimes \bra{u_j} + \bra{u_i} \otimes \bra{\partial_{k_x} u_j} \right) \times \\ \left(\ket{\partial_{k_y} u_i}\otimes \ket{u_j} + \ket{u_i} \otimes \ket{\partial_{k_y} u_j}\right) + \text{c.c.}
	\end{multline}
Expanding the products leads to
\begin{multline}
    \mathcal{B}_0 = \mathcal{B}_i + \mathcal{B}_j + i \big(\braket{\partial_{k_x} u_i|u_i} \braket{u_j|\partial_{k_y} u_j} \\ + \braket{u_i | \partial_{k_y} u_i} \braket{\partial_{k_x} u_j|u_j} - \text{c.c.}\big).
\end{multline}
The normalization condition implies that $\braket{\partial_{k_\mu} u_l|u_l}$ are purely imaginary, so their product is real and cancels against the complex conjugate contribution.
Notice that the resulting expression can be written entirely in terms of the Berry curvatures of the different bands of the original non-interacting model
\begin{align}
	\mathcal{B}_0 = \begin{cases}
	\mathcal{B}_{-\uparrow} + \mathcal{B}_{-\downarrow} \text{ for orbital HK,} \\
	2\mathcal{B}_- \text{ for momentum-mixing HK}.
	\end{cases}
\end{align}
This non-interacting limit, illustrated through examples in Sec.~\ref{sec:examples}, is well defined. We therefore only need to determine whether the two-particle Berry curvature remains connected to the Hall conductivity in the interacting case.

\subsubsection{Link with the Hall conductivity}

We now calculate the Hall conductivity for these models to determine whether the two-particle Berry curvature provides access to this physical observable.
We recall that, for a unique ground state, the Hall conductivity is obtained from the Kubo formula as
\begin{equation}
	\sigma_{xy} = \frac{ie^2\hbar}{V} \sum_{n>0} \frac{\bra{0}v_x \ket{n}\bra{n} v_y \ket{0} - \text{c.c.}}{(E_0-E_n)^2},
\end{equation}
where $V$ is the volume of the system, $\ket{0}$ and $E_0$ are the many-body ground state and its energy, respectively, and $\ket{n}$ denotes an excited state with energy $E_n$.

The velocity operator in second quantization is defined from the non-interacting Hamiltonian, with the derivative taken in the orbital basis, as
\begin{align}
	{\bm{v}} &= \sum_{{\bm{k}}\substack{\alpha_1\sigma_1 \\\alpha_2\sigma_2}} \bra{{\bm{k}}\alpha_1\sigma_1} \boldsymbol{\nabla}_{\bm{k}} H_0({\bm{k}}) \ket{{\bm{k}}\alpha_2\sigma_2} c_{{\bm{k}}\alpha_1\sigma_1}^\dagger c_{{\bm{k}}\alpha_2\sigma_2} \\
	&= \sum_{\bm{k}} \bm{\nabla}_{\bm{k}} H_0(\bm{k}) = \sum_{\bm{k}} \bm{\nabla}_{\bm{k}} H(\bm{k}),
\end{align}
where, in the last step, we use the fact that the interaction term is independent of $\bm{k}$ in the orbital basis.

Since the Hamiltonian is diagonal in ${\bm{k}}$, we can choose a basis of excited states $\lbrace\ket{n}\rbrace$ consisting of tensor products over ${\bm{k}}$, like in Eq.~(\ref{eq:eigenstate_product}).

We can now evaluate the matrix elements of the velocity operator entering the Kubo formula. Since the eigenstates are product states in reciprocal space, this gives
\begin{equation}
	\bra{0} \bm{v} \ket{n} = \sum_{\bm{k}} \bra{0_{\bm{k}}} \bm{\nabla}_{\bm{k}} H(\bm{k}) \ket{n_{\bm{k}}}.
\end{equation}
This expression shows that, for any $\bm{k}$, $\ket{n_{\bm{k}}}$ must contain the same number of particles as $\ket{0_{\bm{k}}}$, namely two particles in our case. Consequently, the sum over $n>0$ in the Kubo formula reduces to the two-particle sector, and the difference between the eigenenergies becomes
\begin{align}
	E_0-E_n &= E_0(\bm{k})- E_n(\bm{k}),
\end{align}
with $E_n(\bm{k})$ such that
\begin{align}
    H(\bm{k}) \ket{n_{\bm{k}}} = E_n(\bm{k}) \ket{n_{\bm{k}}}.
\end{align}
Using the derivative of the preceding Schrödinger equation, we finally obtain the Hall conductivity in terms of the two-particle Berry curvature
\begin{equation}\label{eq:hall_conductivity}
	\sigma_{xy} = \frac{e^2}{h} \int \frac{\text{d}{\bm{k}}}{2\pi} \mathcal{B}_0({\bm{k}}).
\end{equation}

Consequently, the two-particle Berry curvature satisfies all three requirements: it has a meaningful non-interacting limit, its integral yields the Hall conductivity, and it captures a direct physical property of the time-evolved two-particle states. Whenever the ground states $\ket{0_{\bm{k}}}$ are well behaved, namely whenever a gauge can be chosen in which they are smooth, this curvature integrates to an integer, and the Hall conductivity is quantized.

\subsection{Example: applications with the Haldane model}\label{sec:examples}
\subsubsection{Orbital model}

\begin{figure}[!t]
	\centering
	\includegraphics[width = \linewidth]{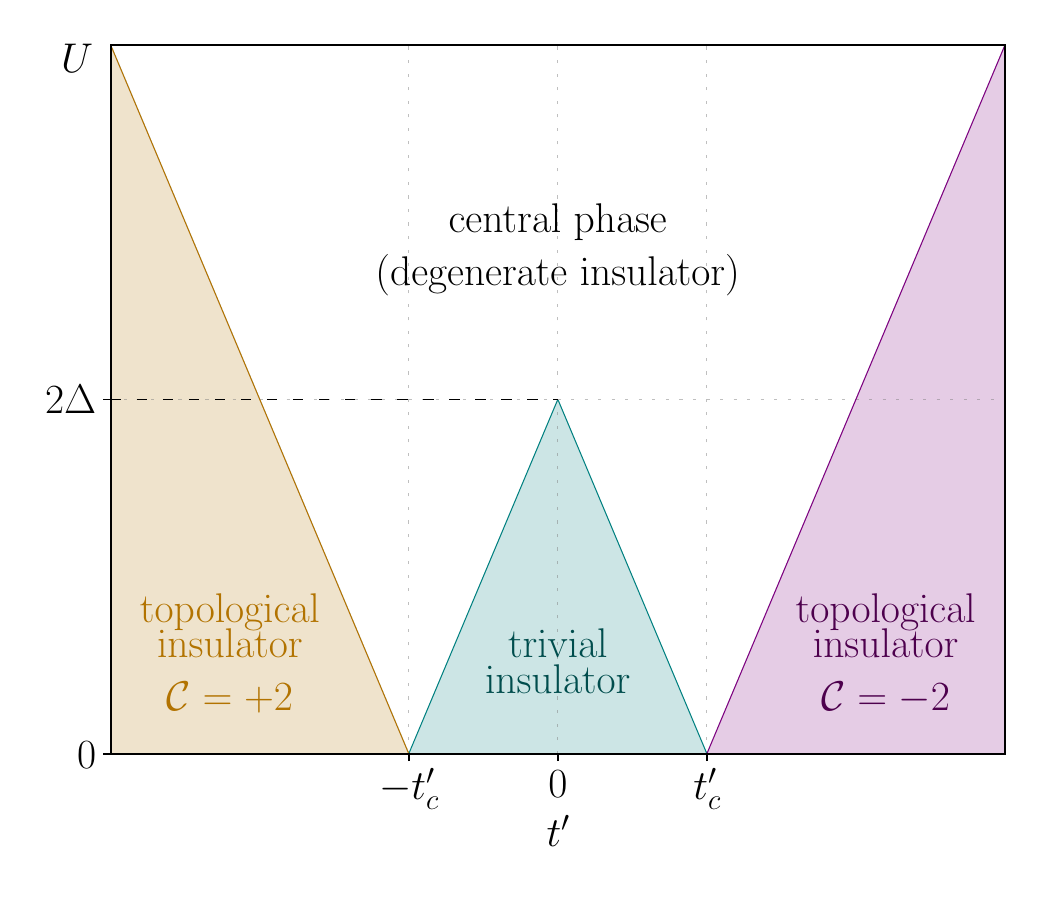}
	\caption{Phase diagram of the spinful Haldane model with orbital Hatsugai-Kohmoto interaction for a fixed value of $\Delta$. The critical next-nearest-neighbour hopping is $t_c'=\Delta/(3\sqrt{3})$. Solid lines indicate the closing of the many-body gap.}
	\label{fig:phase_diagram}
\end{figure}

We now exemplify the use of the two-particle Berry curvature with the orbital HK spinful Haldane model, whose critical interaction strength is defined in Eq.~(\ref{eq:critical_u}). At this value, the many-body gap closes at one of the Dirac points of the model, which signals a potential topological phase transition. To characterize the phases below $U_c$, we use the two-particle Berry curvature to calculate the corresponding Chern number, which coincides with the Hall conductivity, and thereby obtain the phase diagram shown in Fig.~\ref{fig:phase_diagram} \cite{Sinha2025}.

At $U=0$, we recover the phase diagram of the non-interacting model, with insulating phases separated by metallic transitions at $t'=t'_c$. These three insulating phases are characterized by different topological invariants. At $t'=0$, one finds topologically trivial gapped graphene, which remains trivial in the vicinity of this value. For $t'$ larger than the critical value $t'_c$, a band inversion occurs at one of the Dirac points, and the system becomes topological with a non-zero Chern number $\mathcal{C}$.

Upon turning on interaction $U$, the many-body gap remains open, and the two-particle Chern number obtained by integrating the two-particle Berry curvature remains unchanged from its non-interacting value until $U$ reaches $U_c$. When $U>2\Delta$, no value of $t'$ can stabilize the trivial insulating phase, whereas the topological phases can still be stabilized by increasing $\vert t'\vert$.

The central phase of the diagram corresponds to a finite many-body gap but a degenerate ground state. More precisely, at the Dirac points, the Hubbard dimers have a gapped ground-state manifold that is twofold degenerate within the two-particle sector. This degeneracy makes the description in terms of the two-particle Berry curvature ill-defined at these points. Note that single-particle excitations remain gapped, as do two-particle excitations.

\begin{figure*}[!ht]
    \centering
    \includegraphics[width=1\linewidth]{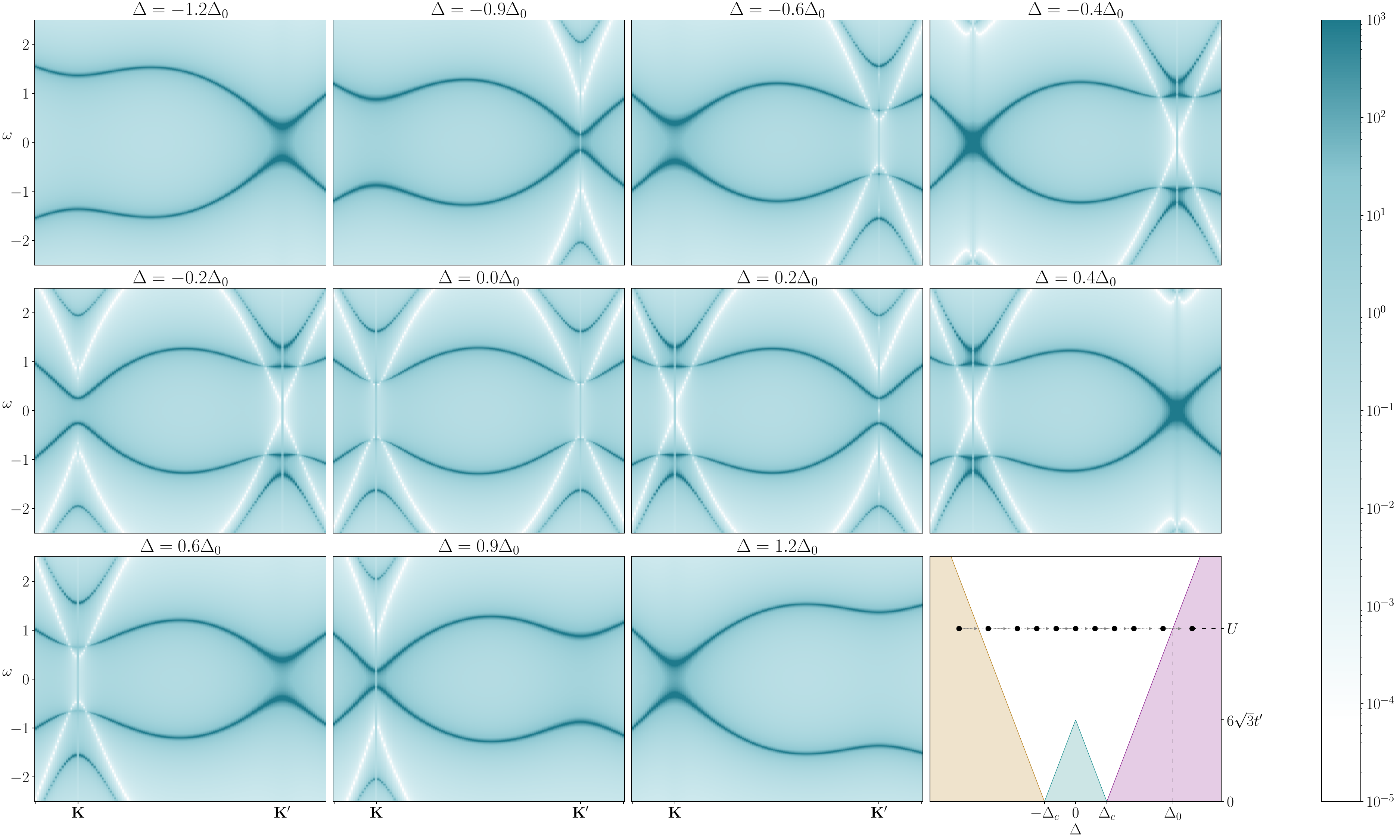}

    \caption{Evolution of the absolute value of $\text{det}\left[{\bm{G}}({\bm{k}},\sigma)\right]$ restricted to the ground space in the topological phase of the spinful Haldane model with orbital Hatsugai-Kohmoto interaction, along a path in the phase diagram $(\Delta, U)$ represented by the different dots (bottom right panel), with $\Delta_c = 3\sqrt{3}t'$ and $\Delta_0=\Delta_c+U/2$. The energies are given in units of $t$. The calculations are performed at half-filling ($\mu=U/2$) with parameters $t'=0.1t$, $U=3t$ and $\eta=0.01t$. Closures of the many-body gap or the gap between the bands of zeroes are observed.}
    \label{fig:green_transition}
\end{figure*}

In Fig.~\ref{fig:green_transition}, we show the determinant of the Green's function $\bm{G}(\bm{k},\sigma)$ of the model along a path connecting the two topological insulating phases discussed above. This path crosses the central phase, where the ground state is degenerate at the Dirac points. The Green's function shown is therefore not well defined at these points, but we are only interested in its global analytical structure. Changing the topological invariant of a given band requires the many-body gap to close. Along this path, the many-body gap closes twice, once at each Dirac point, when crossing the critical line $U=U_c$. However, within the degenerate insulating phase, we also observe two crossings of bands of zeros, again at the Dirac points, suggesting that these zeros may also play a role in the change of the topological invariant.

\subsubsection{Momentum-coupling model}

\begin{figure*}[!ht]
    \centering
    \subfloat[]{%
        \includegraphics[width=0.7\textwidth]{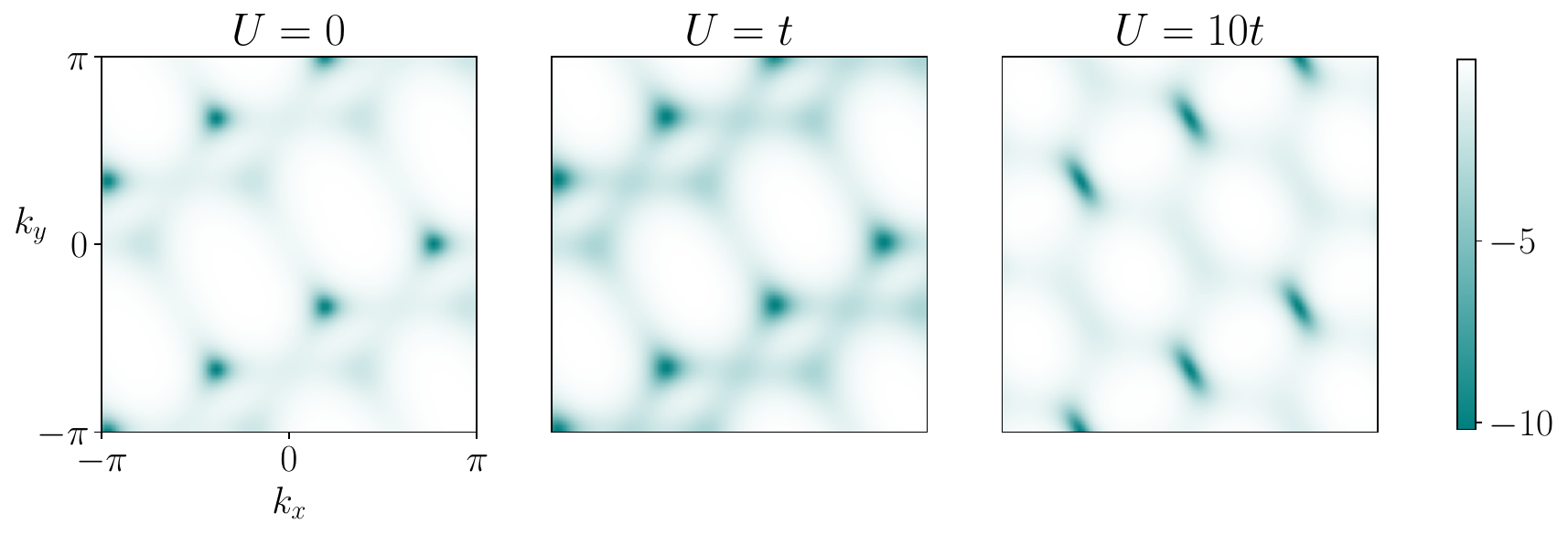}%
        \label{fig:berry_hkq_oneQ}%
    }
    \\
    
    \subfloat[]{%
        \includegraphics[width=0.7\textwidth]{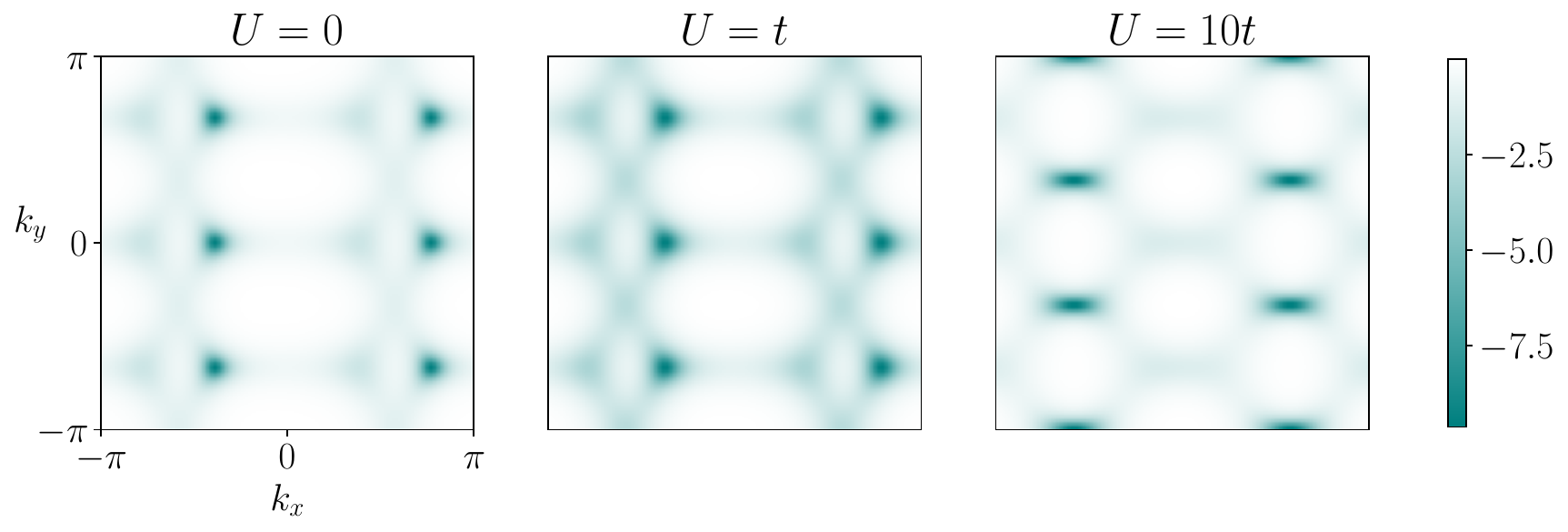}%
        \label{fig:berry_hkq_otherQ}%
    }

    \caption{Two-particle Berry curvatures of the Haldane model with momentum-mixing Hatsugai-Kohmoto interaction for different values of the interaction strength. The calculations are performed with parameters $t'=0.1t$, $\Delta=0.2t$, $\phi=\pi/2$ at half-filling ($\mu=U$) on the honeycomb lattice. (a) $\mathbf{Q} = \mathbf{b}_1^*/2$ (b) $\mathbf{Q} = (\mathbf{b}_1^*+\mathbf{b}_2^*)/2$ where $\mathbf{b}_1^*$ and $\mathbf{b}_2^*$ are the two vectors generating the reciprocal space of the honeycomb lattice.}
    \label{fig:berry_hkq}
\end{figure*}

We now apply the two-particle Berry curvature to a model with momentum-mixing HK interactions, again taking $H_0=H_\text{Haldane}$.
In this system, the many-body gap remains open upon turning on $U$, so we expect the topology of the interacting system to coincide with its $U=0$ limit. In Fig.~\ref{fig:berry_hkq}, we plot the two-particle Berry curvature for different values of $U$ and for two distinct choices of the vector $\mathbf{Q}$.

For $U=0$, the system is non-interacting, and we recover two copies of the Berry curvature of the original Haldane model, shifted by $\mathbf{Q}$. Within half of the Brillouin zone, the total integral is exactly equal to that of one copy over the full Brillouin zone.

When $U\neq0$, the two copies of the Berry curvature hybridize, leaving the total integral unchanged and therefore preserving both the Hall conductivity and the corresponding topological invariant. However, the local distribution of the Berry curvature evolves, modifying the corresponding anomalous velocity of the two-particle states. Indeed, if electron pairs could be distinguished according to their momentum, their resulting transverse drift would depend on the interaction strength.

\section{Discussion}\label{sec:discussion}

We obtained a many-body Berry curvature that naturally takes a two-particle form as a consequence of the choice of interaction, which effectively reduces the problem to Hubbard dimers. At half-filling, each dimer is therefore described entirely within its two-particle sector. This construction can be extended by enlarging the size of the unit cell while maintaining half-filling. For instance, if the interaction couples $N$ orbitals, the resulting framework defines an $N$-particle Berry curvature that satisfies the three requirements: it reduces to the sum of $N$ non-interacting Berry curvatures, its integral over the reduced Brillouin zone yields the Hall conductivity, and it describes the anomalous velocity of an $N$-particle state initially prepared such that the quasimomenta of the $N$ electrons are related: they are identical in the orbital case, while they differ by $\mathbf{Q}$ in the momentum-mixing case.

Under this construction, the Hubbard interaction can be viewed as an orbital Hatsugai-Kohmoto interaction whose unit cell coincides with the full crystal. The total Hilbert space can no longer be decomposed into smaller independent sectors, and the many-body ground state is correlated across the full set of degrees of freedom. In this limit, the Brillouin zone collapses to a single point, and the corresponding Berry curvature no longer has any momentum-resolved structure: it is reduced to a single value. By construction, this value is, up to the conductance quantum, equal to the Hall conductivity. It therefore also coincides with the twisted-boundary-condition Berry curvature $\mathcal{B}(\bm{\theta})$ used by Niu, Thouless and Wu to define the many-body Chern number \cite{Niu1985}.

This viewpoint offers a new perspective on the definition of Berry curvature in interacting systems. In the single-particle framework, the Berry curvature describes the dynamics of individual electrons and has a well-defined $\bm{k}$-space structure. In the fully many-body framework, by contrast, it describes the dynamics of the entire set of electrons, but no longer admits a $\bm{k}$-resolved interpretation. Orbital Hatsugai-Kohmoto interactions with progressively larger unit cells provide a natural bridge between these two descriptions. This suggests that an object combining a full $\bm{k}$-space structure with the three requirements introduced above may not exist in general.

The requirements introduced above to define a Berry curvature may therefore be too restrictive, and an object satisfying all of them may not exist in general. In particular, while the semiclassical interpretation of one-particle dynamics is well captured by the Berry curvature in non-interacting systems, isolating such low-particle-number states in the presence of interactions is generally unrealistic. Alternatively, as in the case of the twisted-boundary-condition Berry curvature, the corresponding description involves the dynamics of the entire set of electrons. The assumption that a system can be described solely in terms of single-particle excitations is in fact justified only in metallic systems, and only in the vicinity of their Fermi surfaces. This observation suggests that a semiclassical description in terms of a Berry curvature may survive only at the Fermi level, rather than throughout the entire Fermi sea \cite{Haldane2004a,Pasqua2025}.

\section*{Acknowledgments}

We would like to thank Axel Guille and Fr\'ed\'eric Pi\'echon for fruitful discussions. This work was financially supported by a PhD scholarship from \'Ecole polytechnique (AMX).

%\nocite{*}
\bibliography{ref}

\appendix

\section{Quantum geometric tensor in terms of Green's functions}\label{app:qgt_green}
We begin by once again differentiating the Schrödinger equation for the Bloch Hamiltonian in terms of Green's functions,
\begin{multline}
\bm{G}_0^R(\bm{k};\epsilon_{\bm{k}\lambda}-\mu)^{-1} \ket{\partial_{k_\mu} u_{\bm{k}\lambda}} \\ = - \left(\partial_{k_\mu} \bm{G}_0^R(\bm{k};\epsilon_{\bm{k}\lambda}-\mu)^{-1}\right) \ket{u_{\bm{k}\lambda}}.
\end{multline}
One may formally multiply this equation on the left by the Green's function, despite the fact that it diverges at the eigenenergy.
Substituting this expression directly into Eq.~(\ref{eq:qgt}) immediately yields the proposed formula Eq.~(\ref{eq:formule_mark}). It remains to show that this procedure is in fact well defined. To do so, we examine the relevant limit. Differentiating the inverse Green's function defined in Eq.~(\ref{eq:def_green_ni}), we obtain
\begin{multline}
	\partial_{k_\mu} \bm{G}_0^R(\bm{k};\omega)^{-1} = \sum_\lambda\Big[-\left(\partial_{k_\mu} \epsilon_{\bm{k}\lambda}\right) \ket{u_{\bm{k}\lambda}}\bra{u_{\bm{k}\lambda}}  \\ + \left(\omega+i\eta-(\epsilon_{\bm{k}\lambda}-\mu)\right) \left(\ket{\partial_{k_\mu} u_{\bm{k}\lambda}}\bra{u_{\bm{k}\lambda}} +\text{c.c.}\right)\Big].
\end{multline}
Multiplication on the left by the Green's function then gives
\begin{multline}
	\bm{C}_\mu(\bm{k};\omega)\equiv\bm{G}^R_0(\bm{k};\omega) \partial_{k_\mu}\left(\bm{G}^R_0(\bm{k};\omega)^{-1}\right) \\ = \sum_\lambda \frac{-\partial_{k_\mu} \epsilon_{\bm{k}\lambda}}{\omega+i\eta-(\epsilon_{\bm{k}\lambda}-\mu)}\ket{u_{\bm{k}\lambda}}\bra{u_{\bm{k}\lambda}} +\sum_\lambda \ket{u_{\bm{k}\lambda}}\bra{\partial_{k_\mu} u_{\bm{k}\lambda}} \\ + \sum_{\lambda,\xi} \frac{\omega+i\eta-(\epsilon_{\bm{k}\lambda}-\mu)}{\omega+i\eta-(\epsilon_{\bm{k}\xi}-\mu)} \braket{u_{\bm{k}\xi}|\partial_{k_\mu} u_{\bm{k}\lambda}} \ket{u_{\bm{k}\xi}}\bra{u_{\bm{k}\lambda}}.
\end{multline}
The frequency-dependent generalisation of the quantum geometric tensor introduced in Eq.~(\ref{eq:dynamical_qgt}) can therefore be written as
\begin{multline}
	\mathcal{Q}^\lambda_{\mu\nu}(\bm{k};\omega) = \sum_{\xi\neq\lambda} \bra{u_{\bm{k}\lambda}} \bm{C}_\mu(\bm{k};\omega)^\dagger \ket{u_{\bm{k}\xi}} \times \\\bra{u_{\bm{k}\xi}} \bm{C}_\nu(\bm{k};\omega) \ket{u_{\bm{k}\lambda}}.
\end{multline}
From the previous expression, it follows that for $\xi\neq\lambda$,
\begin{multline}
	\bra{u_{\bm{k}\xi}} \bm{C}_\nu(\bm{k};\omega) \ket{u_{\bm{k}\lambda}} = \braket{\partial_{k_\nu}u_{\bm{k}\xi}|u_{\bm{k}\lambda}} \\ + \frac{\omega+i\eta-(\epsilon_{\bm{k}\lambda}-\mu)}{\omega+i\eta-(\epsilon_{\bm{k}\xi}-\mu)} \braket{u_{\bm{k}\xi}|\partial_{k_\mu} u_{\bm{k}\lambda}} \\
	\xrightarrow[\omega \to (\epsilon_{\bm{k}\lambda}-\mu)]{} \braket{\partial_{k_\nu}u_{\bm{k}\xi}|u_{\bm{k}\lambda}} = - \braket{u_{\bm{k}\xi}|\partial_{k_\nu} u_{\bm{k}\lambda}}.
\end{multline}
Consequently,
\begin{align}
	\lim_{\omega\to(\epsilon_{\bm{k}\lambda}-\mu)} \mathcal{Q}^\lambda_{\mu\nu}(\bm{k};\omega) &= \sum_{\xi\neq\lambda} \braket{\partial_{k_\mu} u_{\bm{k}\lambda} | u_{\bm{k}\xi}}\braket{u_{\bm{k}\xi} | \partial_{k_\nu} u_{\bm{k}\lambda}} \\
	&= Q_{\mu\nu}^\lambda(\bm{k}),
\end{align}
which establishes the desired result.

\section{Time-evolution of a two-particle state}\label{app:time_evolution}
Before directly performing the calculation, let us clarify the meaning of the Bloch states. Indeed, $\ket{0_{\bm{k}}}$, as written in Eq.~(\ref{eq:ground_orbitalHK}) in terms of the operators $c_{\bm{k}\alpha\sigma}^\dagger$, is an eigenstate of the full Hamiltonian. Since the velocity operator is diagonal in momentum space, we are only interested in the periodic part of $\ket{0_{\bm{k}}}$. Denoting this part by $\ket{u_{0\bm{k}}}$, we have
\begin{equation}
	\ket{0_{\bm{k}}} = \text{e}^{i\bm{k}\cdot(\bm{r}_1+\bm{r}_2)} \ket{u_{0\bm{k}}} \text{ with } \ket{u_{0\bm{k}}} = \begin{pmatrix}
		g_{AB}(\bm{k}) \\ g_{BA}(\bm{k}) \\ g_{AA}(\bm{k}) \\ g_{BB}(\bm{k})
	\end{pmatrix},
\end{equation}
where $\bm{r}_1$ and $\bm{r}_2$ are the position operators of two different electrons. This expression is the exact analogue of Bloch's theorem for single particles. We can then write
\begin{equation}
	\bra{0_{\bm{k}}} \bm{v} \ket{0_{\bm{k}}} = \bra{u_{0\bm{k}}}  \bm{v}(\bm{k}) \ket{u_{0\bm{k}}} \text{ with } \bm{v} = \bm{v}_1+\bm{v}_2,
\end{equation}
with $\bm{v}(\bm{k})$ the Bloch formulation of the velocity operator in the subspace of states with quasimomentum $\bm{k}$.

At time $t$, we note the evolved state
\begin{equation}
	\ket{\psi_{0}(t)} = \text{e}^{i\bm{k}(t)\cdot\bm{r}} \ket{\mathscr{U}_{0\bm{k}}(t)}.
\end{equation}
To address the question of the average velocity, we return to a derivation similar to the non-interacting framework to express the periodic part of the time-evolved two-particle state.
Solving the Schrödinger equation at first order in the electric field leads to the expression
\begin{multline}\label{eq:first_order_u_two_particles}
	\ket{\mathscr{U}_{0\bm{k}}(t)} = \text{e}^{-i\varphi_{\mathcal{P}}}\Big[\ket{u_{0\bm{k}(t)}} \\ -ie\hbar \bm{E}\cdot \sum_{\lambda\neq0} \frac{\bra{u_{\lambda\bm{k}(t)}}\bm{v} \ket{u_{0\bm{k}(t)}}}{\left[E_\lambda(\bm{k}(t)) - E_0(\bm{k}(t))\right]^2}\ket{u_{\lambda\bm{k}(t)}}\Big],
\end{multline}
where, like in the non-interacting case,
\begin{itemize}
	\item $\varphi_{\mathcal{P}}$ is the sum of a dynamical phase and a Berry phase. This Berry phase could immediately be used to define a Berry curvature. However, we first derive the equation of motion in order to obtain a physically motivated definition, and compare it with the geometric one afterwards.
	\item $\ket{u_{\lambda\bm{k}}}$ and $E_\lambda(\bm{k})$ are the eigenstates and corresponding eigenvalues of the two-particle sector Hamiltonian $H({\bm{k}})\vert_{2\text{ part}}$. Since the ground state is gapped, this expression is well-defined.
\end{itemize}
Calculating the average velocity in this evolved state leads finally to Eq.~(\ref{eq:kp_two}).

\section{Orbital HK spinful Haldane model}\label{app:spinful_haldane}
We diagonalize in this section the spinful Haldane model coupled to an orbital HK interaction in order to show that the ground state is in the two-particle sector, unique, and gapped when $U<U_c$. We consider half-filling with $\mu=U/2$.

\subsection{One- and three-particle states}

For the one-particle sector, the Hamiltonian can be written in the basis 
\begin{equation}
\left\lbrace c_{A\uparrow}^\dagger\vert\varnothing\rangle, c_{B\uparrow}^\dagger\vert\varnothing\rangle, c_{A\downarrow}^\dagger\vert\varnothing\rangle, c_{B\downarrow}^\dagger\vert\varnothing\rangle \right\rbrace.
\end{equation}
It takes the form
\begin{multline} H({\bm{k}})\vert_{1\text{ part}} = \overbrace{(h_0({\bm{k}})-\mu)}^{=-U/2}\mathbf{1} \\+\begin{pmatrix}h_z^\uparrow({\bm{k}}) & t\gamma_{\bm{k}}^* & 0& 0 \\ t\gamma_{\bm{k}} & -h_z^\uparrow({\bm{k}}) & 0 & 0 \\ 0& 0& h_z^\downarrow({\bm{k}}) & t\gamma_{\bm{k}}^* \\ 0 &0  & t\gamma_{\bm{k}} & -h_z^\downarrow({\bm{k}}) \end{pmatrix}.
\end{multline}
For the three-particle sector, we use the basis
\begin{equation}\left\lbrace c_{\alpha\sigma}^\dagger c_{\bar\alpha\uparrow}^\dagger c_{\bar\alpha\downarrow}^\dagger\vert\varnothing\rangle\right\rbrace
\end{equation}
ordered according to $\alpha\sigma\in\left\lbrace A\uparrow,B\uparrow,A\downarrow,B\downarrow\right\rbrace$. The Hamiltonian reads 
\begin{multline}H({\bm{k}})\vert_{3\text{ part}} = \overbrace{\big(U+3(h_0({\bm{k}})-\mu)\big)}^{=-U/2}\mathbf{1}\\
+\begin{pmatrix}-h_z^\downarrow({\bm{k}}) & -t\gamma_{\bm{k}} & 0& 0 \\ -t\gamma_{\bm{k}}^* & h_z^\downarrow({\bm{k}}) & 0 & 0 \\ 0& 0& -h_z^\uparrow({\bm{k}}) & -t\gamma_{\bm{k}} \\ 0 &0  & -t\gamma_{\bm{k}}^* & h_z^\uparrow({\bm{k}}) \end{pmatrix}.
\end{multline}
The identity term explicitly reflects the fact that this sector describes three-particle states, each containing exactly one doubly occupied orbital and therefore incurring the interaction energy cost $U$. The minus signs in the matrix arise from the fermionic anticommutation relations together with the chosen ordering of the basis states.

Owing to particle-hole symmetry, the one- and three-particle sectors of the Hamiltonian, $H({\bm{k}})\vert_{1\text{ part}}$ and $H({\bm{k}})\vert_{3\text{ part}}$, share the same eigenvalues, while their eigenstates are related by the particle-hole transformation $P$.
The lowest excitation energy is given by
\begin{equation}\label{eq:ground_13}
	E_{1,3}^\text{min}({\bm{k}}) = -U/2 - \sqrt{\abs{t\gamma_{\bm{k}}}^2 + \max_\sigma{h_z^\sigma({\bm{k}})^2}}.
\end{equation}
In the zero- and four-particle sectors, the eigenstates have zero energy. They cannot consequently be ground states of the dimer as the one- and three-particle sectors contains states with negative (and then lower) energy.

\subsection{Two-particle states}
We now consider the Bloch Hamiltonian for doubly occupied states. Because the Hamiltonian commutes with the spin operators in this case, we use the adapted basis
\begin{multline}
	\Big\lbrace c_{A\uparrow}^\dagger c_{B\uparrow}^\dagger\ket\varnothing, c_{A\downarrow}^\dagger c_{B\downarrow}^\dagger\ket\varnothing, \frac1{\sqrt2}\left(c_{A\uparrow}^\dagger c_{B\downarrow}^\dagger + c_{A\downarrow}^\dagger c_{B\uparrow}^\dagger\right)\ket\varnothing, \\ \frac1{\sqrt2}\left(c_{A\uparrow}^\dagger c_{B\downarrow}^\dagger - c_{A\downarrow}^\dagger c_{B\uparrow}^\dagger\right)\ket\varnothing,  c_{A\uparrow}^\dagger c_{A\downarrow}^\dagger\ket\varnothing, c_{B\uparrow}^\dagger c_{B\downarrow}^\dagger\ket\varnothing\Big\rbrace.
\end{multline}
The first three states form a spin-triplet sector ($S=1$), while the last three correspond to spin-singlet states ($S=0$). In this basis, the Hamiltonian is block-diagonal
\begin{multline}\label{eq:h2partOrbitalHaldane}
	H({\bm{k}})\vert_{2 \text{ part}} = -2\mu\mathbf{1} + \begin{pmatrix}\mathbf{0} & \mathbf{0} \\ \mathbf{0} & A \end{pmatrix}, \\
	\text{ with } A = \begin{pmatrix}
		0&\sqrt{2} t\gamma_{\bm{k}} & \sqrt{2} t\gamma_{\bm{k}}^*\\
		\sqrt{2} t\gamma_{\bm{k}}^* & U + 2h_z({\bm{k}})& 0 \\
		\sqrt{2} t\gamma_{\bm{k}}&0&U - 2h_z({\bm{k}})
	\end{pmatrix}.
\end{multline}
The characteristic polynomial of $A$, the sub-Hamiltonian restricted to the spin-singlet sector, is given by
\begin{multline}
	\chi_A(X) = X^3 -2U X^2 + \left[U^2-4h_z({\bm{k}})^2-4\abs{t\gamma_{\bm{k}}}^2\right]X \\ + 4U\abs{t\gamma_{\bm{k}}}^2.
\end{multline}

We denote by $\epsilon_1\leq\epsilon_2\leq\epsilon_3$ the three real roots of $\chi_A$, so that, matching the coefficients yields the system
\begin{equation}\label{eq:system_groundstate}
	\begin{cases} \epsilon_1+\epsilon_2+\epsilon_3 = 2U,\\
	\epsilon_1\epsilon_2\epsilon_3 = -4U\abs{t\gamma_{\bm{k}}}^2, \\
	\epsilon_1\epsilon_2 + \epsilon_2\epsilon_3 + \epsilon_1\epsilon_3 = U^2-4\left(h_z({\bm{k}})^2 + \abs{t\gamma_{\bm{k}}}^2\right).\end{cases}
\end{equation}
The case $\epsilon_1=\epsilon_2=\epsilon_3$ is excluded, since it requires $\epsilon=2U/3$ and then $U^2\propto -\abs{\gamma_{\bm{k}}}^2$. This only occurs for $U=0$ and $t\gamma_{\bm{k}}=h_z({\bm{k}})=0$. This last equation describes a situation which is never realized in the Brillouin zone for $t'\neq0$. The case $\epsilon_1=\epsilon_2<\epsilon_3$ is also not generic, since it would imply either
\begin{itemize}
	\item $\epsilon_3\leq0$, and therefore $\epsilon_1,\epsilon_2\leq0$, which would require $U<0$, excluded in our setting with positive values of the interaction;
	
	\item $\epsilon_1=0$,  which, from the two last equations, occurs only at ${\bm{k}}=\pm\mathbf{K}$ and for $U=2\abs{h_z(\pm\mathbf{K})}$. We then define the critical interaction strength 
	\begin{equation}
		U_c=2\min_\pm\abs{h_z(\pm\mathbf{K})}.
	\end{equation}
\end{itemize}
Consequently, for $U<U_c$, we necessarily have $\epsilon_1<\epsilon_2\leq\epsilon_3$. Denoting $x_\pm$ the critical points of the derivative $\chi_A'$, i.e.
\begin{equation}
	x_\pm = \frac{2U}3 \pm \frac{U}3\sqrt{1+12\frac{h_z({\bm{k}})^2+\abs{t\gamma_{\bm{k}}}^2}{U^2}}, \text{ with } x_-<x_+,
\end{equation}
and analysing the variations of $\chi_A$ (see Tab.~\ref{tab:var_degeneracy}), we obtain the bound
\begin{equation}
	\epsilon_1< x_-.
\end{equation}

Straightforward algebra shows that the corresponding energy (after substracting the chemical potential term) satisfies
\begin{equation}
	x_--U \leq E_{1,3}^\text{min} \Rightarrow E_2 \equiv \epsilon_1-U< E_{1,3}^\text{min},
\end{equation}
where the one- and three-particle lower energies are defined in Eq.~(\ref{eq:ground_13}).

We still need to verify that $E_2=E_2^\text{min}$. The remaining eigenvalues of the Hamiltonian written in Eq.~(\ref{eq:h2partOrbitalHaldane}) (for the spin-triplet states) are equal to $-U$, so that it suffices to determine when $\epsilon_1$ changes sign. From Eq.~(\ref{eq:system_groundstate}), we find that $\epsilon_1=0$ implies ${\bm{k}}=\pm\mathbf{K}$. At these points, one has explicitly $\epsilon_1=U-2h_z(\mathbf{K})$, so that for $U<U_c$ we always have $\epsilon_1<0$. Consequently, $\epsilon_1-U$ is the lowest energy.

\begin{table}[!t]
\centering
\includegraphics[width=1\linewidth]{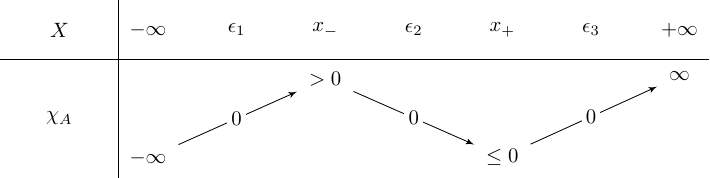}
\caption{Schematic behaviour of the characteristic polynomial $\chi_A$ in the case where it has at least two different roots $\epsilon_1<\epsilon_2\leq\epsilon_3$, implying $\chi_A(x_-)>0$.}
\label{tab:var_degeneracy}
\end{table}

\end{document}